\documentclass[aps,prl,reprint,superscriptaddress,amsmath,amssymb]{revtex4-2}
\usepackage{graphicx}
\usepackage{bm}
\usepackage{booktabs}
\usepackage{xcolor}
\usepackage[colorlinks=true,linkcolor=blue!50!black,citecolor=blue!50!black,urlcolor=blue!50!black]{hyperref}

\newcommand{\dg}{^\circ}
\newcommand{\bP}{\beta_{\rm Planck}}

\newcommand{\ACTxP}{ACT$\times$\textit{Planck}}
\newcommand{\Planck}{\textit{Planck}}

\begin{document}

\title{Polarization Calibration Tensions in Cosmic Birefringence Measurements \\ Using the CMB}

\author{Anto I.\ Lonappan}
\email{alonappan@ucsd.edu}
\affiliation{Department of Physics, University of California, San Diego, La Jolla, CA 92093, USA}
\author{Brian Keating}
\affiliation{Department of Physics, University of California, San Diego, La Jolla, CA 92093, USA}
\author{Kam Arnold}
\affiliation{Department of Physics, University of California, San Diego, La Jolla, CA 92093, USA}
\affiliation{Department of Astronomy \& Astrophysics, University of California, San Diego, La Jolla, CA 92093, USA}

\date{\today}

\begin{abstract}
Cosmic birefringence has been reported with a statistical significance of $4.8\sigma$ in a joint ACT and \Planck{} analysis that calibrates \Planck{} with Galactic dust and ACT with an optics model. In this work, instead of using Galactic dust, we transfer the ACT instrument calibration to \Planck{} through cross-spectra that isolate the polarization-angle calibration offset between the two instruments, separate from any uniform cosmic rotation. 
Our calibration method agrees with the previous joint analysis on the relative angles of all 19 maps, but calibrating \textit{Planck} with ACT gives $\beta_{\rm Planck}=0.05^\circ\pm0.12^\circ$. Calibrating \textit{Planck} separately with the ACT 90-GHz and 150-GHz channels gives birefringence angles that differ at 2.6$\sigma$. The current evidence for cosmic birefringence is limited by the methods and uncertainty of polarization angle calibration.
\end{abstract}

\maketitle

\textit{Introduction}.---A pseudoscalar field coupled to electromagnetism through a Chern--Simons term rotates the polarization of light that crosses a changing field value~\cite{Carroll1990,Carroll1998,Lue1999}. For the cosmic microwave background (CMB), an isotropic rotation by an angle $\beta$, known as cosmic birefringence, converts $E$ into $B$ modes and produces an $EB$ correlation that $\Lambda$CDM forbids~\cite{Lue1999,Komatsu2022}. A detection would point to axion-like dark matter or dark energy and to parity violation in the dark sector~\cite{Komatsu2022}.

Analyses of \Planck{} found $\beta\simeq0.3\dg$--$0.35\dg$~\cite{Minami2020,DiegoPalazuelos2022,Eskilt2022}, reaching $0.342\dg{}^{+0.094\dg}_{-0.091\dg}$ ($3.6\sigma$) with WMAP~\cite{EskiltKomatsu2022}; ACT DR6 gives $0.215\dg\pm0.074\dg$~\cite{DiegoPalazuelosKomatsu2025}. A joint ACT+\Planck{} analysis including cross-spectra reports $\beta=0.277\dg\pm0.057\dg$, excluding zero at $4.8\sigma$~\cite{Eskilt2026}.

All these measurements share a limitation. The CMB constrains only the total rotation $\theta_i=\alpha_i+\beta$ of each map $i$, where $\alpha_i$ is the polarization-angle miscalibration of the instrument~\cite{Wu2009,Komatsu2011,Keating2013,Kaufman2014}. A common $\alpha$ is exactly degenerate with $\beta$, so a significant measurement of $\beta\approx0.3^\circ$ requires an absolute calibration uncertainty below $0.1^\circ$, whereas the pre-flight calibration of the \textit{Planck} High Frequency Instrument (HFI) is uncertain at $\approx0.3^\circ$~\cite{Rosset2010}. In the Minami--Komatsu (MK) method~\cite{Minami2019,Minami2020}, Galactic emission, rotated by $\alpha_i$ but not by $\beta$, breaks the degeneracy once the intrinsic dust $EB$ is modeled~\cite{Clark2021,Vacher2023,HerviasCaimapo2024}. Alternatively, an optics model constrains $\alpha_i$ directly, to $0.09\dg$--$0.11\dg$ per band for ACT~\cite{Murphy2024}. The joint result uses dust for \Planck{} and optics for ACT; its two legs prefer $0.387\dg\pm0.094\dg$ (\Planck{}) and $0.207\dg\pm0.073\dg$ (ACT), and $\beta=0$ would require miscalibration and dust $EB$ to deviate jointly from their priors~\cite{Eskilt2026}.

\begin{figure*}[t]
\centering
\includegraphics[width=\textwidth]{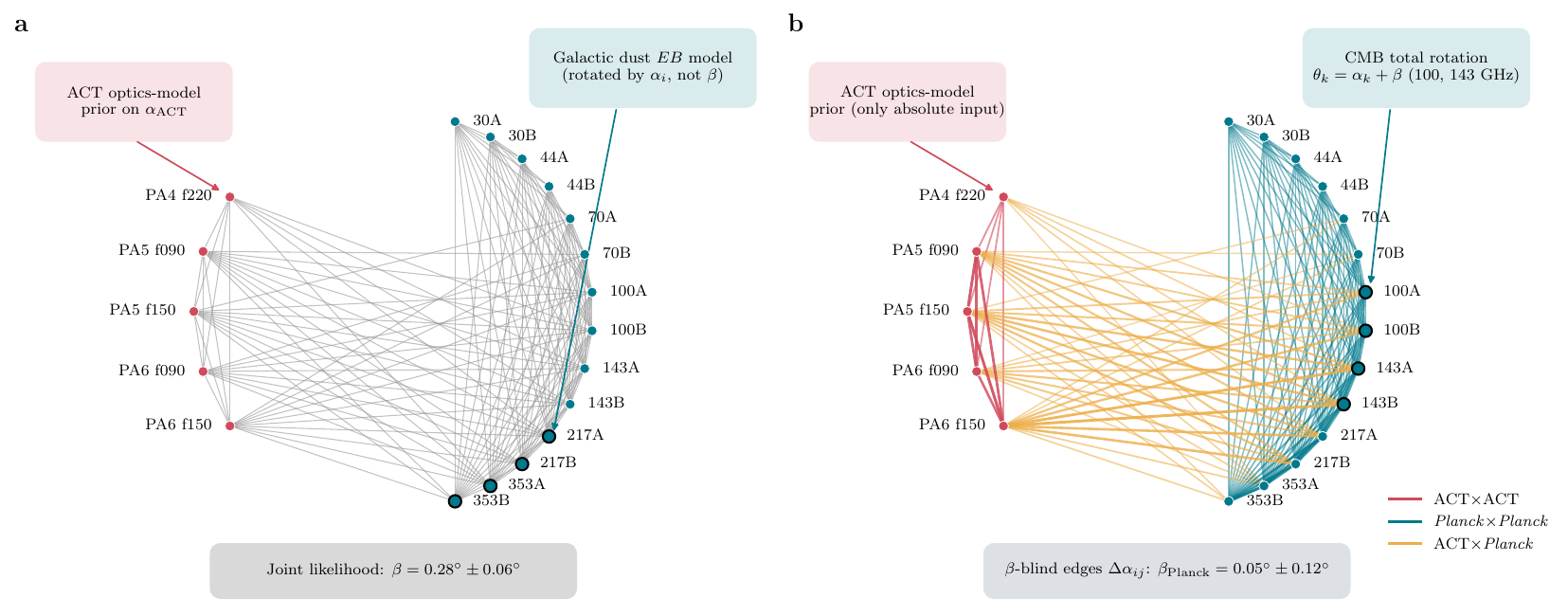}
\caption{Two routes to an absolute polarization angle on the measured calibration network of 5 ACT bands (red) and 14 \Planck{} maps (teal). (a)~The MK solution fixes the \Planck{} angles with Galactic dust and constrains ACT with its optics-model prior. (b)~This work: the only absolute input is the ACT optics model. Lines are the 137 birefringence-blind pair measurements $\Delta\alpha_{ij}$, colored by spectrum block, with width and opacity increasing with precision. The \ACTxP{} pair difference measurements carry the ACT calibration to \Planck{}, where the CMB total rotations of the 100- and 143-GHz maps (outlined) give $\bP$.}
\label{fig:routes}
\end{figure*}

That argument treats the two calibrations as independent evidence. They can instead be compared directly. ACT and \Planck{} observe the same sky at $600\lesssim\ell\lesssim2000$, and their cross-spectra fix $\alpha_{\rm ACT}-\alpha_{\rm Planck}$ through an estimator in which $\beta$ cancels identically~\cite{Lonappan2026}. The same geometry was developed to cross-calibrate instruments within the Simons Observatory~\cite{LonappanSO2026,Rigouzzo:2026gzc}; here we apply it to real data for the first time, carrying the ACT instrument calibration to \Planck{} without reference to dust (Fig.~\ref{fig:routes}). We show that the network of 19 maps reproduces the dust-calibrated relative angles yet assigns \Planck{} $\bP=0.048\dg\pm0.123\dg$: the rotation that the dust calibration attributes to the sky is attributed instead to the \Planck{} instrument. Transferring separately through the ACT 90- and 150-GHz channels gives \Planck{} angles that differ at a local $2.60\sigma$. No explicit foreground $EB$ model, \Planck{} calibration prior or $\Lambda$CDM template is used.

\textit{Birefringence-blind estimator}.---Following Ref.~\cite{Lonappan2026}, for maps $i$ and $j$ we form
\begin{equation}
D_{ij,\ell}\equiv C_\ell^{B_iE_j}-C_\ell^{E_iB_j},\qquad S_{ij,\ell}\equiv C_\ell^{E_iE_j}+C_\ell^{B_iB_j}.
\label{eq:DS}
\end{equation}
Rotating maps $i$ and $j$ by $\theta_i$ and $\theta_j$, respectively, gives exactly
\begin{equation}
D_{ij}=\bar S_{ij}\sin2\Delta\alpha_{ij}+\bar D_{ij}\cos2\Delta\alpha_{ij},
\label{eq:rot}
\end{equation}
where bars denote pre-rotation spectra and $\Delta\alpha_{ij}=\theta_i-\theta_j=\alpha_i-\alpha_j$, so $\beta$ cancels for any value. For the CMB, $\bar D_{ij}=0$ even with a cosmological $EB$, because both maps see the same $E$ and $B$ fields. For foregrounds, $\bar D_{ij}$ vanishes for same-frequency pairs and, for cross-frequency pairs, whenever foreground $E$ and $B$ share a frequency scaling; on \Planck{} data the residual bias from possible differences in this scaling is below $0.01\dg$~\cite{Lonappan2026}. With $X_b=\tfrac12(S_{ij}+S_{ji})_b$ and $Y_b=D_{ij,b}$ in multipole bin $b$, we minimize the errors-in-variables profile likelihood
\begin{equation}
Q_{ij}(\delta)=\sum_b\frac{\left[Y_b\cos2\delta-X_b\sin2\delta\right]^2}{\cos^22\delta\,{\rm Var}\,Y_b+\sin^22\delta\,{\rm Var}\,X_b}
\label{eq:Q}
\end{equation}
over $|\delta|<3\dg$, with variances, including ${\rm Cov}(C^{E_iB_j},C^{E_jB_i})$, from the likelihood covariance of Ref.~\cite{Eskilt2026}.

We use the spectra, covariances and MK posterior chain of the joint ACT DR6 + \Planck{} PR4 analysis~\cite{Eskilt2026}: five ACT bands~\cite{Louis2025,Naess2025} and fourteen \Planck{} NPIPE detector-split maps from 30 to 353\,GHz~\cite{Planck2020NPIPE}, on an $f_{\rm sky}=0.92$ mask. The 30- and 44-GHz half-mission maps share one angle each, leaving 17 independent angles. Calibration priors are $0.09\dg$ (PA4, PA5) and $0.11\dg$ (PA6), correlated at $\rho=0.9$ within an optics tube~\cite{DiegoPalazuelosKomatsu2025,Murphy2024}; $0.31\dg$ ($\rho=0.31$) for HFI; and $1\dg$ for LFI. The MK chain also samples three filamentary-dust $EB$ amplitudes applied to HFI spectra below $\ell\approx600$. Of 171 pairs, 137 yield a minimum with positive curvature and $|\hat\delta|\le0.99\times3\dg$. The other 34 (25 ACT$\times$LFI, 5 LFI$\times$LFI and 4 involving PA4 f220 or 353\,GHz) have a median single-pair Fisher error of $5.2\dg$, against $0.64\dg$ for retained pairs, and carry 0.03\% of the summed Fisher weight.

\textit{Calibration network}.---The pair angles $\bm d$ constrain the map angles $\bm x$ through $\bm d=A\bm x+\bm n$~\cite{Lonappan2026}, where $A$ is the incidence matrix of the graph whose nodes are the maps and whose edges are the pair measurements. Since $A\bm 1=0$, the common mode, which carries $\beta$, is an exact gauge freedom: the network fixes every difference but no absolute angle. We solve in the sum-zero subspace,
\begin{equation}
\hat{\bm x}=Q\left(Q^{\sf T}A^{\sf T}C_d^{-1}AQ\right)^{-1}Q^{\sf T}A^{\sf T}C_d^{-1}\bm d,
\label{eq:gls}
\end{equation}
with $Q$ an orthonormal basis orthogonal to $\bm 1$ and $C_d$ the non-diagonal pair covariance propagated from the bandpower covariance.

\textit{Comparison with the previous joint analysis.}---The MK posterior gives $\beta=0.277\dg\pm0.056\dg$, 17 angles and three dust-$EB$ amplitudes. Because both estimators use the same spectra, their errors are correlated; to compare them we linearize them about the bandpowers $\bm C$. Implicit differentiation of $\partial_\delta Q_{ij}=0$ gives the pair response $R^d=-(\partial^2_\delta Q)^{-1}\partial_\delta\partial_{\bm C}Q$; the MK posterior-mean response is $R^{\rm MK}={\rm Cov}_{\rm post}(\bm\vartheta,\partial_{\bm C}\ln\mathcal L)$; and the MK prior centres respond as $\Sigma P$, with $\Sigma$ the posterior covariance and $P=\Pi^{-1}$ the prior precision. For a quantity built from the generalized least-squares (GLS) and MK estimates, with gradient $g$ with respect to the prior centres,
\begin{equation}
C_\Delta=(R^{\rm GLS}-MR^{\rm MK})\,C_{\rm spec}\,(R^{\rm GLS}-MR^{\rm MK})^{\sf T}+g\,\Pi\,g^{\sf T},
\label{eq:CDelta}
\end{equation}
where $C_{\rm spec}$ is the bandpower covariance and $M$ maps MK parameters onto the compared quantity. We estimate $R^{\rm MK}$ from 4,096 posterior draws with a split-sample estimator. Omitting the prior term would shrink anchored errors from $0.061\dg$--$0.071\dg$ to $0.046\dg$--$0.052\dg$.

\begin{figure*}[t]
\centering
\includegraphics[width=0.85\textwidth]{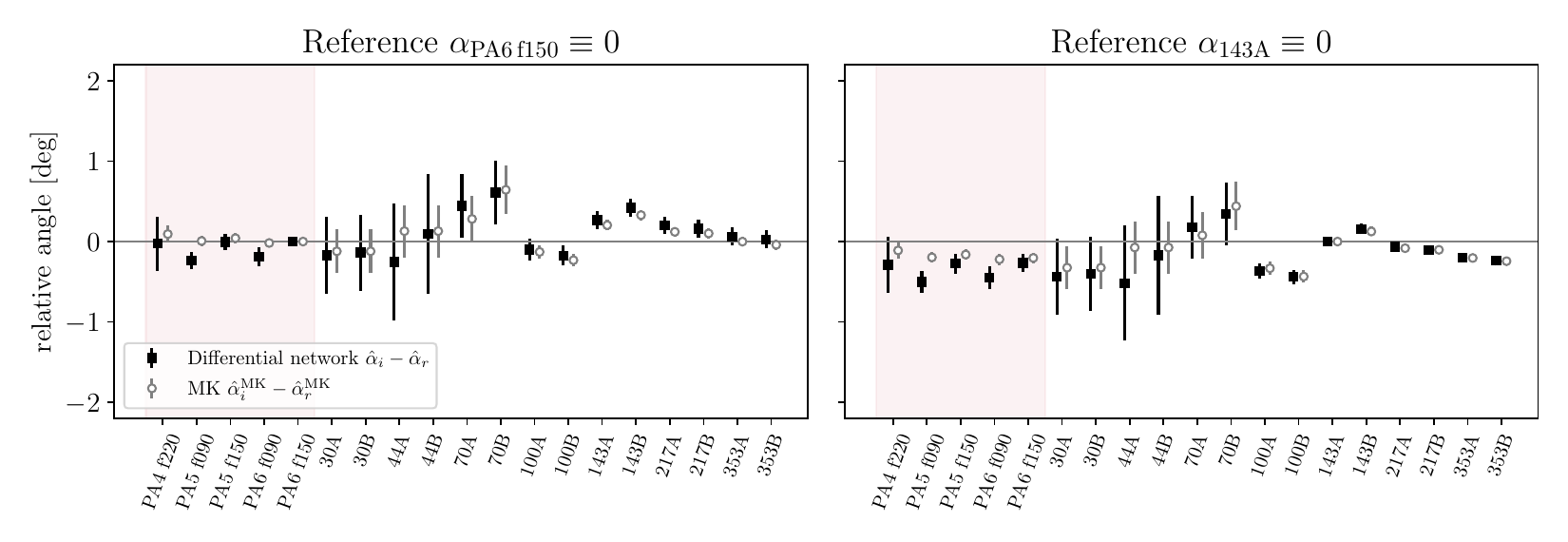}
\caption{Relative polarization angles of the 19 maps from the differential network (squares) and the MK posterior (circles), referenced to ACT PA6 f150 (left) and \Planck{} 143A (right); shading marks ACT channels. Significances quoted in the text use the shared-data covariance of Eq.~(\ref{eq:CDelta}), not the quadrature sum of the plotted errors. The full-network statistic, $\chi^2=19.1/18$, is gauge invariant.}
\label{fig:gauge}
\end{figure*}

The two solutions agree on the relative calibration (Fig.~\ref{fig:gauge}): over the 18 identifiable modes, $\chi^2=19.1$ (PTE $=0.38$), independent of reference map; the spectral term alone gives 21.6 (PTE $=0.25$). Relative angles that the joint likelihood infers with the help of dust are recovered without the dust model. Within this overall agreement, the network resolves individual-band deviations: the PA5 and PA6 90-GHz angles lie below their MK values by $2.80\sigma$ and $1.56\sigma$ relative to PA6 f150, and by $2.67\sigma$ and $1.89\sigma$ relative to \textit{Planck} 143A. This matches the unexplained 90/150-GHz angle discrepancy reported by ACT within a single optics tube, which its optics model does not predict~\cite{Louis2025}. The differential network reveals such single-band anomalies directly, without any absolute calibration. Pair by pair, the standardized differences $z_{ij}=[\hat d_{ij}-(\langle\alpha_i\rangle_{\rm MK}-\langle\alpha_j\rangle_{\rm MK})]/\sigma_{\Delta,ij}$, with $\sigma_{\Delta,ij}$ from Eq.~(\ref{eq:CDelta}), have $\max|z_{ij}|=2.83$, with 97\% within $2\sigma$; their means are $-0.26$, $-0.10$ and $-0.40$ for ACT$\times$ACT, \Planck$\times$\Planck{} and \ACTxP{} pairs. The cross-experiment pairs carry the largest coherent offset, and it is this offset that moves the absolute angle of \Planck{}.

\textit{Transfer of the ACT calibration}.---To reach an absolute angle we use the total CMB rotation of individual maps. Setting $\beta\to0$ and $\alpha_i\to\theta_i$ in the MK residual $\bm v_b=A_b\bm C^{\rm o}_b-B_b\bm C^{\Lambda{\rm CDM}}_b$ removes the template, leaving $\bm v_b=A_b(\bm\theta)\bm C^{\rm o}_b$, which depends only on the observed $EE$, $BB$ and $EB$. We maximize its Gaussian likelihood, including the angle-dependent covariance and determinant. Foreground $EE$ and $BB$ rotate by $\alpha_i$, the CMB by $\alpha_i+\beta$; for an uncorrelated mixture with $D_X=C^{EE}_X-C^{BB}_X$ and no intrinsic foreground $EB$,
\begin{equation}
\theta_{\rm eff}\simeq\alpha+\beta\,D_{\rm CMB}/(D_{\rm CMB}+D_{\rm fg}),
\label{eq:dilution}
\end{equation}
so residual foregrounds dilute a cosmic rotation but cannot create one. We then fit, by GLS, the 19 map angles and $\bP$ to
\begin{equation}
\hat d_{ij}=\alpha_i-\alpha_j,\quad
\hat\theta_k=\alpha_k+\bP,\quad
0=\alpha_a+\epsilon_a,
\label{eq:transfer}
\end{equation}
namely the 137 pair angles, the total rotations of the CMB-dominated maps $k\in$\{100A, 100B, 143A, 143B\}, and the ACT optics-model prior $\bm\epsilon\sim\mathcal N(0,\Pi_{\rm ACT})$ on the five ACT bands, the only absolute input. The pair and rotation blocks share spectra, with covariance $RC_{\rm spec}R^{\sf T}$ for $R=(R^d;R^\theta)$; the spectral block is whitened with no modes discarded and solved by singular-value decomposition.

\begin{figure}[t]
\centering
\includegraphics[width=\columnwidth]{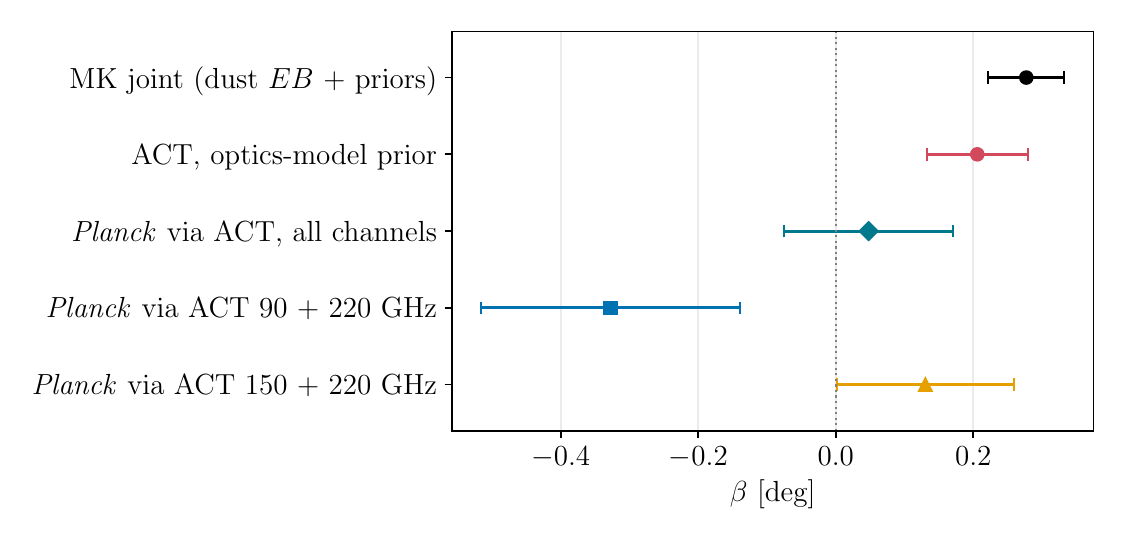}
\caption{Birefringence angle from the MK joint posterior, from ACT with its optics-model prior, and from \textit{Planck} calibrated via all ACT channels, the ACT 90 + 220\,GHz channels, or the ACT 150 + 220\,GHz channels. Only the ACT maps and their prior change between the \textit{Planck} rows. Error bars are $1\sigma$ and add the statistical and calibration uncertainties in quadrature; the MK error marginalizes over its calibration priors. The 90- and 150-GHz routes differ at $2.60\sigma$.}
\label{fig:beta}
\end{figure}

Applied to ACT's own rotations, this returns $\beta_{\rm ACT}=0.206^\circ\pm0.036^\circ\,({\rm stat})\pm0.064^\circ\,({\rm cal})$, reproducing the ACT-only $0.207\dg\pm0.073\dg$~\cite{Eskilt2026}. For \Planck{} we find (Fig.~\ref{fig:beta})
\begin{equation}
\beta_{\rm Planck}=0.048^\circ\pm0.103^\circ\,({\rm stat})\pm0.066^\circ\,({\rm cal}), 
\label{eq:bP}
\end{equation}
with $\chi^2=102.3$ for 126 degrees of freedom.  The calibration term propagates the ACT optics-model prior through the network to \textit{Planck}. Under the ACT calibration, \Planck{} shows no evidence for cosmic birefringence.

The \Planck{} CMB data are not what changes: for 143A, compare our total rotation $\theta=0.391^\circ$ to $\alpha^{\rm MK}_{143A}+\beta^{\rm MK}=0.393^\circ$ from the joint analysis. What changes is how this rotation is divided between sky and instrument. Under the ACT calibration, all eight HFI maps show miscalibration angles $0.20^\circ$--$0.23^\circ$ larger than in the joint analysis (e.g., $\alpha_{143A}=0.33^\circ\pm0.13^\circ$ vs $0.12^\circ\pm0.07^\circ$), while the ACT angles move by $0.00\dg$--$0.11\dg$ toward their prior centre. About $0.06\dg$ of the HFI shift comes from returning ACT to its prior centre and $0.15\dg$ from the ACT--\Planck{} offset measured by the cross-spectra. Because both estimates use the same spectra, we evaluate their difference with the correlated covariance of Eq.~(\ref{eq:CDelta}):
\begin{equation}
\beta_{\rm Planck}-\beta^{\rm MK}=-0.230^\circ\pm0.111^\circ,
\end{equation}
a 2.1$\sigma$ shift. Since the \textit{Planck} total rotations are the same in both analyses, this shift arises entirely from the change in absolute calibration. As a check, combining our total rotations with the joint-analysis angles recovers $\beta\approx0.27^\circ$--$0.28^\circ$ for individual ACT and \textit{Planck} channels, so the same \textit{Planck} spectra give $\beta\approx0.27^\circ$ with the dust calibration and $\approx0.05^\circ$ with the ACT calibration.

\textit{Frequency dependence}.---We next change which ACT spectral bands carry the calibration, keeping all \Planck{} maps and total rotations and removing the omitted ACT maps, their pair difference measurements and their prior (111 and 113 pairs remain). The two 90-GHz channels (PA5, PA6) with PA4 220\,GHz give $\beta^{90+220}_{\rm Planck}=-0.328^\circ\pm0.176^\circ\,({\rm stat})\pm0.066^\circ\,({\rm cal})$ ($\chi^2=75.7/100$); the two 150-GHz channels with 220\,GHz give $\beta^{150+220}_{\rm Planck}=+0.130^\circ\pm0.109^\circ\,({\rm stat})\pm0.069^\circ\,({\rm cal})$ ($85.5/102$). With route responses $R_r$ and prior responses $g_r$ embedded in the five-band basis, so that the shared 220-GHz prior and the $\rho=0.9$ intra-tube prior correlation are retained,
\begin{equation}
\sigma^2_{r-s}=(R_r-R_s)C_{\rm spec}(R_r-R_s)^{\sf T}+(g_r-g_s)\Pi_{\rm ACT}(g_r-g_s)^{\sf T},
\label{eq:routediff}
\end{equation}
and
\begin{equation}
\bP^{90+220}-\bP^{150+220}=-0.458\dg\pm0.176\dg,
\label{eq:split}
\end{equation}
a local $2.60\sigma$ difference. The 220-GHz channel alone gives $-0.622\dg\pm0.839\dg$; without it the routes give $-0.325\dg\pm0.190\dg$ and $+0.137\dg\pm0.130\dg$, so the separation persists. Since the \Planck{} total rotations are identical across these fits, they estimate the same rotation under different transferred calibrations, not a frequency-dependent cosmic rotation. No ACT-based route recovers a significant \Planck{} rotation.

\textit{Joint estimate.}---Fitting a single $\beta$ to the ACT and \textit{Planck} total rotations, with both telescopes calibrated by the ACT optics model, gives $\beta=0.200^\circ\pm0.036^\circ\,({\rm stat})\pm0.064^\circ\,({\rm cal})$ ($2.7\sigma$). It lies close to ACT alone rather than between ACT and \textit{Planck} because both share the same calibration, whose uncertainty does not average down; \textit{Planck} adds only its difference from ACT, which is weakly constrained. Separate angles improve the fit by only $\Delta\chi^2=1.6$. Without any absolute calibration the two angles are individually undetermined, but their difference is not: $\beta_{\rm ACT}-\beta_{\rm Planck}=0.141^\circ\pm0.102^\circ$ ($1.4\sigma$), independent of both the ACT prior and the dust model. Relative to MK, the joint angle falls by $0.078^\circ\pm0.050^\circ$ and its significance from $4.8\sigma$ to $2.7\sigma$, nearly all supplied by ACT. In summary, estimates calibrated by dust give $0.26^\circ$--$0.28^\circ$, and those calibrated by the full ACT optics model give $0.05^\circ$--$0.21^\circ$.

\textit{Robustness}.---Refitting the \ACTxP{} pair difference measurements in $600\le\ell<1000$, $1000\le\ell<1300$, $1300\le\ell<1600$ and $1600\le\ell\le2001$ gives $\bP=0.200\dg\pm0.146\dg$, $-0.120\dg\pm0.190\dg$, $-0.251\dg\pm0.339\dg$ and $0.288\dg\pm0.771\dg$, within $1.70\sigma$, $1.23\sigma$, $0.93\sigma$ and $0.31\sigma$ of the baseline, with no monotonic trend and no significant \Planck{} rotation. Raising $\ell_{\rm min}$ of the \Planck{} total-rotation fit to 200, 400, 600 and 800 gives $0.050\dg$, $0.049\dg$, $0.065\dg$ and $-0.079\dg$ ($\sigma=0.12\dg$--$0.16\dg$), so low-$\ell$ foregrounds do not drive the result. Uncertainties use linearized propagation of the bandpower covariance at fixed GLS weights, and the $2.60\sigma$ frequency difference is a local significance, uncorrected for the exploratory selections.

\textit{Discussion}.--- 
In this work, the relative calibration of 19 maps from two experiments is reproduced without the dust model. With the MK joint-analysis calibration, individual ACT and \textit{Planck} channels each recover $\beta\approx0.28^\circ$, whereas ACT with its own optics model gives $0.21^\circ$. Given the ACT optics model, transferred through the cross-spectra, \Planck{} gives $\bP=0.05\dg\pm0.12\dg$, and the 90- and 150-GHz transfers disagree at $2.6\sigma$.

The two routes to an absolute angle largely agree on relative angle, apart from tension in the ACT 90-GHz channels, but disagree on the absolute instrumental calibration. Thus the $4.8\sigma$ significance depends on adopting the dust calibration route for \Planck{} and ACT optics model prior. The ACT instrument calibration route gives different results depending on which ACT frequencies carry the calibration. To understand this result, we must consider that the dust $EB$ may be mis-modeled, so that part of the \Planck{} instrumental rotation is absorbed into $\beta$~\cite{Clark2021,Vacher2023,HerviasCaimapo2024}, or the ACT optics model may carry a residual error, which could differ by band, as the ACT DR6 discussion of its 90- and 150-GHz angles suggests~\cite{Louis2025}.  
Other unidentified systematic uncertainties that affect this cross-spectral analysis, such as foreground structure, could also be important.

The evidence for cosmic birefringence is currently limited by polarization-angle calibration rather than by statistics. The cross-experiment differential calibration shown in this work directly compares instrumental calibrations, breaking the $\alpha$--$\beta$ degeneracy, and can accompany any $EB$-based analysis. Its precision, set here by the \ACTxP{} pair measurements, will improve with future higher-precision maps. 
Absolute angle calibration measurements will also need to be improved to take advantage of that higher precision. 
Development of dedicated calibration equipment and campaigns for future experiments such as Simons Observatory and LiteBIRD is underway with the aim of achieving that, e.g.  \cite{Ritacco2024,Nati2017,Coppi2025}. 
A combined understanding of absolute calibration and foreground structure will be needed for a convincing detection of $\beta$.

\begin{acknowledgments}
We thank J.~R.~Eskilt for making the joint ACT+\Planck{} pipeline and likelihood products public, and the ACT and \Planck{} Collaborations for their public data. This work used NumPy, SciPy, Matplotlib, HEALPix, NaMaster and emcee, and resources of NERSC. We acknowledge the use of Claude Opus 5.5 to improve the readability of the manuscript and code. Our code is available at \url{https://github.com/antolonappan/cbpact}.
\end{acknowledgments}


\begin{thebibliography}{99}
\bibitem{Lonappan2026} A. I. Lonappan, B. Keating, and K. Arnold, Astrophys. J. Lett. \textbf{1009}, L12 (2026).
\bibitem{LonappanSO2026} A. I. Lonappan \textit{et al.} (in preparation).
\bibitem{Carroll1990} S. M. Carroll, G. B. Field, and R. Jackiw, Phys. Rev. D \textbf{41}, 1231 (1990).
\bibitem{Carroll1998} S. M. Carroll, Phys. Rev. Lett. \textbf{81}, 3067 (1998).
\bibitem{Lue1999} A. Lue, L. Wang, and M. Kamionkowski, Phys. Rev. Lett. \textbf{83}, 1506 (1999).
\bibitem{Komatsu2022} E. Komatsu, Nat. Rev. Phys. \textbf{4}, 452 (2022).
\bibitem{Minami2020} Y. Minami and E. Komatsu, Phys. Rev. Lett. \textbf{125}, 221301 (2020).
\bibitem{DiegoPalazuelos2022} P. Diego-Palazuelos \textit{et al.}, Phys. Rev. Lett. \textbf{128}, 091302 (2022).
\bibitem{Eskilt2022} J. R. Eskilt, Astron. Astrophys. \textbf{662}, A10 (2022).
\bibitem{EskiltKomatsu2022} J. R. Eskilt and E. Komatsu, Phys. Rev. D \textbf{106}, 063503 (2022).
\bibitem{DiegoPalazuelosKomatsu2025} P. Diego-Palazuelos and E. Komatsu, Phys. Rev. D \textbf{113}, L101302 (2026).
\bibitem{Eskilt2026} J. R. Eskilt, Phys. Rev. D \textbf{114}, 043553 (2026).
\bibitem{Wu2009} E. Y. S. Wu \textit{et al.}, Phys. Rev. Lett. \textbf{102}, 161302 (2009).
\bibitem{Komatsu2011} E. Komatsu \textit{et al.}, Astrophys. J. Suppl. Ser. \textbf{192}, 18 (2011).
\bibitem{Keating2013} B. G. Keating, M. Shimon, and A. P. S. Yadav, Astrophys. J. Lett. \textbf{762}, L23 (2013).
\bibitem{Kaufman2014} J. P. Kaufman \textit{et al.}, Phys. Rev. D \textbf{89}, 062006 (2014).
\bibitem{Rosset2010} C. Rosset \textit{et al.}, Astron. Astrophys. \textbf{520}, A13 (2010).
\bibitem{Minami2019} Y. Minami \textit{et al.}, Prog. Theor. Exp. Phys. \textbf{2019}, 083E02 (2019).
\bibitem{Clark2021} S. E. Clark, C.-G. Kim, J. C. Hill, and B. S. Hensley, Astrophys. J. \textbf{919}, 53 (2021).
\bibitem{Vacher2023} L. Vacher \textit{et al.}, Astron. Astrophys. \textbf{672}, A146 (2023).
\bibitem{HerviasCaimapo2024} C. Hervías-Caimapo \textit{et al.}, Phys. Rev. D \textbf{111}, 083532 (2025).
\bibitem{Murphy2024} C. C. Murphy \textit{et al.}, Appl. Opt. \textbf{63}, 5079 (2024).
\bibitem{Louis2025} T. Louis \textit{et al.}, J. Cosmol. Astropart. Phys. \textbf{11} (2025) 062.
\bibitem{Naess2025} S. Naess \textit{et al.}, J. Cosmol. Astropart. Phys. \textbf{11} (2025) 061.
\bibitem{Planck2020NPIPE} Planck Collaboration, Astron. Astrophys. \textbf{643}, A42 (2020).
\bibitem{SO2019} P. Ade \textit{et al.} (Simons Observatory Collaboration), J. Cosmol. Astropart. Phys. \textbf{02} (2019) 056.
\bibitem{Ritacco2024} A. Ritacco \textit{et al.}, Publ. Astron. Soc. Pac. \textbf{136}, 115001 (2024).
\bibitem{Nati2017} F. Nati \textit{et al.}, J. Astron. Instrum. \textbf{6}, 1740008 (2017).
\bibitem{Coppi2025} G. Coppi \textit{et al.}, Proc. SPIE (2025).
\bibitem{LiteBIRD2023} LiteBIRD Collaboration, Prog. Theor. Exp. Phys. \textbf{2023}, 042F01 (2023).
\bibitem{Rigouzzo:2026gzc} C.~Rigouzzo, E.~Lim, S.~Azzoni, and Y.~Liu, arXiv:2606.11300 [astro-ph.CO] (2026).
\end{thebibliography}
\end{document}